\documentclass[aps,prb,reprint,superscriptaddress,longbibliography]{revtex4-2}
\usepackage{amsmath,amssymb,bm}
\usepackage{graphicx}
\usepackage{booktabs}
\usepackage{siunitx}
\usepackage{hyperref}
\usepackage{xcolor}
\hypersetup{colorlinks=true,citecolor=blue,urlcolor=blue,linkcolor=blue}
\newcommand{\tna}{\mathrm{TNA}}
\newcommand{\qo}{\mathrm{QO}}

\newcommand{\ipr}{\mathrm{IPR}}

\makeatletter
\AtBeginDocument{\immediate\write\@auxout{\string\citation{customControl}}}
\makeatother

\begin{document}

\title{Plasmonic Mobility Edges through Resonant Light–Matter Coupling}

\author{Arda Gulucu}
\affiliation{Department of Physics, Bilkent University, 06800 Ankara, T\"urkiye}
\affiliation{UNAM--National Nanotechnology Research Center and Institute of Materials Science and Nanotechnology, Bilkent University, 06800 Ankara, T\"urkiye}
\author{Taylan Yildiz}
\affiliation{Department of Physics, Bilkent University, 06800 Ankara, T\"urkiye}
\author{Emre Ozan Polat}
\email{emre.polat@bilkent.edu.tr}
\affiliation{Department of Physics, Bilkent University, 06800 Ankara, T\"urkiye}
\affiliation{UNAM--National Nanotechnology Research Center and Institute of Materials Science and Nanotechnology, Bilkent University, 06800 Ankara, T\"urkiye}
\author{Bilal Tanatar}
\email{tanatar@fen.bilkent.edu.tr}
\affiliation{Department of Physics, Bilkent University, 06800 Ankara, T\"urkiye}

\date{\today}

\begin{abstract}
Resonant light–matter interactions offer a route to controlling localization in quasiperiodic photonic systems without modifying the underlying lattice geometry. Here, we demonstrate theoretically how coupling localized quantum resonances to a quasiperiodic chain of plasmonic toroidal nanoantennas induces energy-selective localization in an otherwise extended system. By introducing a quasiperiodic modulation of the local plasmon frequencies and light–matter coupling strengths, we establish an exact mapping of the lossless hybrid system onto an energy-dependent Aubry–André model, yielding analytical expressions for the localization thresholds. We show that these thresholds generally fall within spectral gaps owing to the critical nature of the effective Hamiltonian, and derive an analytical detuning condition that brings a mobility edge into the hybrid spectrum. Exact diagonalization and finite-size scaling for chains of up to  resonators establish the separation between localized and extended states and reveal scaling behavior consistent with criticality near the mobility edge. The induced localization persists in the presence of dissipation and beyond nearest-neighbor coupling, while localized hybrid states retain finite, nearly channel-independent radiative linewidths. Furthermore, the quasiperiodic phase enables spatial selection of localized optical hotspots. These findings establish resonant light–matter coupling as a mechanism for engineering plasmonic mobility edges and provide a framework for frequency- and site-selective light–matter interactions at the nanoscale.
\end{abstract}

\maketitle

\section{Introduction}

Quasiperiodic structures interpolate between periodic crystals and random media while retaining deterministic long-range order. The one-dimensional Aubry--Andr\'e (AA) model is the canonical example: an incommensurate sinusoidal onsite potential undergoes an exact self-dual transition from extended to exponentially localized eigenstates at a finite modulation strength \cite{Aubry1980,Harper1955,Sokoloff1985,Jitomirskaya1999}. The transition and its critical states have been observed in ultracold atoms and photonic lattices \cite{Roati2008,Lahini2009}. Treating the phason as a synthetic coordinate further connects quasiperiodic systems to topological pumping and boundary-state physics \cite{Kraus2012,Verbin2013}. Generalized quasiperiodic models with longer-range hopping, additional harmonics, or non-Hermitian terms exhibit mobility edges, intermediate phases, exceptional behavior, and modified transport \cite{Biddle2010,Ganeshan2015,Li2020,Liu2021,Yuce2014,Hatano1996,Longhi2019,Rotter2009,Roy2021,Yildiz2026lyapunov}.

Plasmonic resonators provide a natural but nontrivial optical setting for this physics. Metallic particles confine fields to subwavelength volumes, interact through both near and retarded fields, and exchange energy with radiative and Ohmic reservoirs \cite{Maier2007,Novotny2012,Halas2011}. Quasiperiodic plasmonic chains have already been shown to support mobility edges and intermediate phases generated by long-range electromagnetic interactions \cite{Hu2024}. A gold Harper nanochain has enabled direct near-field observation of topological states \cite{Yan2025}, and quasiperiodic localization in InSb chains has been linked to strong suppression of radiative heat transport in a low-damping regime \cite{Hu2026}. Anderson localization and suppression of propagating plasmons have likewise been investigated in random metallic networks \cite{Schultz2024}. 
\begin{figure*}[t]
\includegraphics[width=0.90\textwidth]{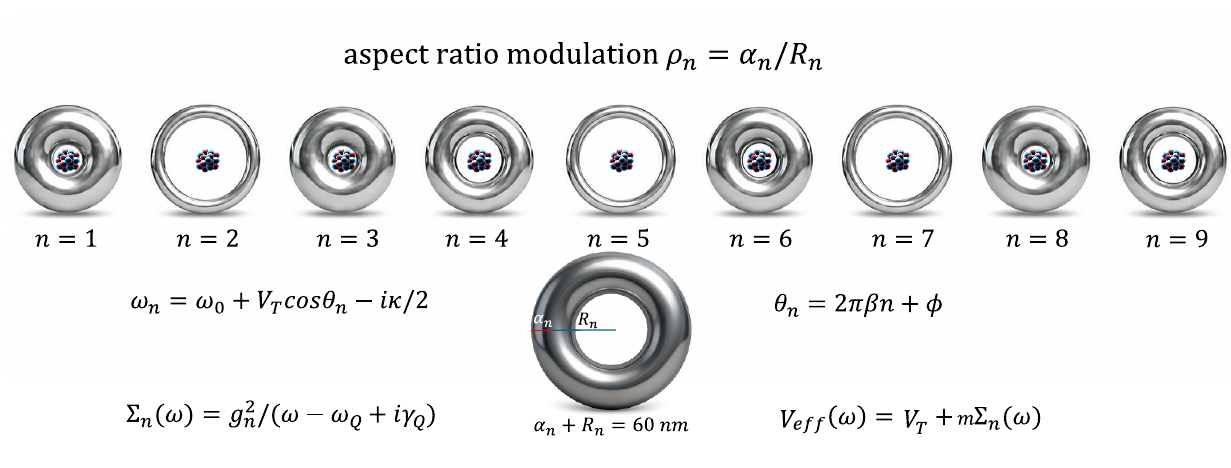}
\caption{Model concept. Quasiperiodic TNA aspect ratios produce diagonal modulation of the local plasmon frequency. Each TNA couples to a narrow QO with quasiperiodically modulated squared coupling. Eliminating the QOs gives an energy-dependent onsite self-energy and the exact lossless criterion $|V_{\rm eff}(E)|=2J$.}
\label{fig:model}
\end{figure*}

 Most existing plasmonic AA constructions encode quasiperiodicity through interparticle spacing, gap size, or a connecting waveguide. The modulation is therefore primarily off diagonal: it changes the coupling matrix and, in realistic structures, simultaneously changes long-range retardation. Here, we investigate a complementary diagonal route. The local resonance of each site is tuned by changing the aspect ratio of a silver toroidal nanoantenna (TNA) while the nominal center-to-center spacing is retained. Full-wave studies of individual TNAs and toroidal dimers have reported visible/NIR resonance tuning, radiatively favorable aspect-ratio intervals, Fano switching by narrow Lorentzian inclusions, strong bonding-mode hotspots, and enhanced emission from nearby quantum dots \cite{Gulucu2025,Gulucu2026,Prodan2003,Nordlander2004}. Moreover, metallic nanorings (nanotori) have been fabricated at the lateral dimensions relevant to the proposed implementation. Zinchenko \textit{et al.} synthesized silver nanorings approximately 100 nm in diameter using toroidal templates \cite{zinchenko2005dna}. Teo \textit{et al.} fabricated gold nanoring arrays by electron-beam lithography with outer diameters of approximately 120 and 130 nm and measured near-infrared plasmon resonances that shifted with ring geometry \cite{teo2010gold}. These experiments motivate the use of ring-shaped plasmonic resonators for geometry-based tuning of the onsite frequencies at fixed lattice spacing.

Visible and near-infrared operation suits molecular emitters, quantum
dots, color centers, and layered-material excitons, and plasmonic Harper
chains already work in this range~\cite{Yan2025}. Analytic mobility edges
are known in generalized AA models~\cite{Biddle2010,Ganeshan2015}, and
exact mobility edges have been engineered in flat-band lattices and in
quasiperiodic chains coupled to auxiliary sublattices
\cite{danieli2015flat,cui2026engineering}. In particular, Danieli et al. \cite{danieli2015flat} demonstrated that quasiperiodic coupling between dispersive and compact flat-band states generates an energy-dependent effective potential and analytically tractable mobility edges. Moreover, Wang et al.~\cite{wang2023engineering} further demonstrated that
the existence of a genuine mobility edge requires
the intersection of the analytical mobility-edge
condition with the energy spectrum, and that this
intersection can be controlled through onsite modulation. In this paper, the edge has a different
origin. Each TNA couples to a narrow local resonance, which adds an
energy-dependent modulation to a chain that is statically below the AA
transition. The mechanism applies to any resonator chain with
quasiperiodic onsite frequencies and local coupling to a narrow resonance;
we use silver TNAs as a candidate implementation.

Our main results are the following. Eliminating the local quantum objects
(QOs) maps the lossless hybrid chain exactly onto an AA model whose
modulation depends on energy, and gives closed-form mobility edges. The
TNAs alone are subcritical, yet the QOs localize the states in a window
near their resonance. These localized states are mostly QO-like, so strong
localization and large plasmonic weight pull in opposite directions. They
survive loss, long-range hopping, and modulated hopping, keep a finite,
nearly channel-independent radiative width, and the phase of the
modulation selects which TNA hosts them. Finally, we show that
closed-form edges of this kind generally fall in spectral gaps, because the
reduced chain is exactly critical there, and we give a detuning of the QOs
that places the edge inside the spectrum.

The resonance frequency of such quantum objects can be
externally controlled, for example, through the
quantum-confined Stark effect in semiconductor quantum
dots or strain-induced shifts of excitonic transitions
\cite{polat2026continuous,laucht2009electrical,aslan2018strain}. The mathematical results are exact for the
Hamiltonians stated below, while the mapping to TNA
geometry is based on previously calculated resonance trends.

The remainder of this paper is organized as follows.
Section~\ref{sec:sec2} introduces the TNA implementation and the
hybrid Hamiltonian, derives the energy-dependent
Aubry--Andr\'{e} model, and establishes the analytical
localization and radiation properties. Section~\ref{sec:sec3} presents
the numerical results and examines the robustness of
localization, collective radiative behavior, and spatial
selectivity. Section~\ref{sec:support} derives the detuning condition
for placing the mobility edge within the hybrid spectrum
and investigates the associated critical behavior.
Section~\ref{sec:sec5} discusses the physical implications and potential
applications of the proposed mechanism. Finally,
Sec.~\ref{sec:sec6} summarizes our conclusions.

\section{TNA implementation and hybrid model}
\label{sec:sec2}
\subsection{TNA geometry and onsite modulation}
\label{sec:geometry}

A TNA is specified by a major radius $R$ and a cross-sectional radius $\alpha$. We use
\begin{equation}
\rho=\frac{\alpha}{R}.
\end{equation}
For a fixed outer size $R+\alpha=\SI{60}{nm}$, the isolated silver-TNA provide a monotonic resonance map over the active toroid associated branch \cite{Gulucu2025}. The interval $0.2\lesssim\rho\lesssim0.6$ is used in the analysis. At larger aspect ratios a sphere-like, loss-dominated branch becomes important and and we exclude it from the present single-mode model.

Because $\omega_{\tna}(\rho)$ is nonlinear, we do not modulate the aspect
ratio directly. We first choose the onsite frequencies,
\begin{equation}
\omega_n=\omega_0+V_T\cos\theta_n,
\qquad
\theta_n=2\pi\beta n+\phi,
\label{eq:onsite}
\end{equation}
and then obtain the aspect ratio of each TNA from the inverse map
\begin{equation}
\rho_n=\omega_{\tna}^{-1}(\omega_n).
\label{eq:inverse}
\end{equation}
The center frequency $\omega_0$ and the amplitude $V_T$ must keep every
$\omega_n$ inside the active branch, between
about $1.46$ and $2.41$~eV \cite{Gulucu2025}.
If we instead varied $\rho_n$ sinusoidally, the chain would still be
quasiperiodic, but the nonlinear map would add higher harmonics to the
onsite frequencies.

\subsection{Hybrid Hamiltonian}
\label{sec:hamiltonian}

We describe each TNA by its dominant bright quasinormal mode, with
annihilation operator $a_n$. In a frame rotating at $\omega_0$, the
nearest-neighbor TNA Hamiltonian is
\begin{align}
\frac{\hat{H}_{\tna}}{\hbar}={}&\sum_{n=1}^{N}\left[V_T\cos\theta_n-\frac{i\kappa}{2}\right]\hat{a}_n^\dagger \hat{a}_n\nonumber\\
&+J\sum_{n=1}^{N-1}\left(\hat{a}_{n+1}^\dagger \hat{a}_n+\hat{a}_n^\dagger \hat{a}_{n+1}\right),
\label{eq:aa}
\end{align}
where $J$ is the coupling between neighboring TNAs and $\kappa$ is the
TNA linewidth, taken equal for all toroids. A uniform linewidth shifts
every eigenvalue by $-i\kappa/2$ and leaves the eigenvectors of the AA
chain unchanged.

We couple each toroid to a narrow oscillator $d_n$, which represents a
molecular, excitonic, or quantum-dot resonance,
\begin{align}
\frac{\hat{H}_{\qo}}{\hbar}&=\sum_n\left(\omega_Q-\frac{i\gamma_Q}{2}\right)\hat{d}_n^\dagger \hat{d}_n,\\
\frac{\hat{H}_{\tna-\qo}}{\hbar}&=\sum_n g_n\left(\hat{a}_n^\dagger \hat{d}_n+\hat{d}_n^\dagger \hat{a}_n\right).
\end{align}
The coupling depends on the local field of the TNA, so it inherits the
same quasiperiodic phase. We modulate its square,
\begin{equation}
g_n^2=g_0^2\left[1+m\cos\theta_n\right],
\qquad 0\le m<1,
\label{eq:gmod}
\end{equation}
because the oscillator strength and the field overlap enter
quadratically. The condition $m<1$ keeps every $g_n$ real and nonzero.

In the single-excitation, or classical linear-response, basis
$\bm\Psi=(a_1,\ldots,a_N,d_1,\ldots,d_N)^T$, the full Hamiltonian is the
$2N\times2N$ matrix
\begin{equation}
\mathcal H=
\begin{pmatrix}
\hat{H}_{\tna} & G\\
G & (\omega_Q-i\gamma_Q/2)I
\end{pmatrix},
\qquad G_{nm}=g_n\delta_{nm}.
\label{eq:fullmatrix}
\end{equation}
We use this matrix for all eigenvalues and eigenvectors, with or without
loss, and the reduced equation of Sec.~\ref{sec:elimination} to interpret
the results.

\subsection{Exact elimination and Fano-induced mobility edges}
\label{sec:elimination}

In the lossless chain, an eigenstate of energy $E$ satisfies
\begin{align}
E a_n&=V_T\cos\theta_n\,a_n+J(a_{n+1}+a_{n-1})+g_n d_n,\\
E d_n&=\omega_Qd_n+g_n a_n.
\end{align}
At $E=\omega_Q$ the second equation gives $a_n=0$, and the first then gives
$d_n=0$, since every $g_n$ is nonzero. No eigenstate therefore lies exactly
at the QO frequency. For $E\ne\omega_Q$ we solve the second equation for
the QO amplitude,
\begin{equation}
d_n=\frac{g_n}{E-\omega_Q}a_n,
\end{equation}
and insert it into the first. With Eq.~\eqref{eq:gmod} this gives
\begin{equation}
J(a_{n+1}+a_{n-1})+V_{\rm eff}(E)\cos\theta_n\,a_n=E_{\rm eff}(E)a_n,
\label{eq:effectiveAA}
\end{equation}
with
\begin{align}
V_{\rm eff}(E)&=V_T+\frac{m g_0^2}{E-\omega_Q},\label{eq:veff}\\
E_{\rm eff}(E)&=E-\frac{g_0^2}{E-\omega_Q}.\label{eq:eeff}
\end{align}
The QOs have been removed exactly. What remains is a chain of TNAs
whose onsite modulation and energy depend on $E$. Similar energy-dependent effective potentials have been obtained in quasiperiodically perturbed flat-band lattices by eliminating compact Fano states \cite{danieli2015flat}.

\begin{figure}[h]
    \centering
    \includegraphics[width=\linewidth]{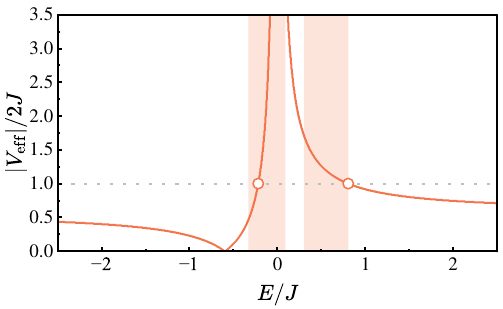}
    \caption{$|V_{\rm eff}(E)|/2J$ for $\omega_Q=0$. Circles mark
    $E_c^{(-)}/J=-0.219$ and $E_c^{(+)}/J=0.810$. The dotted line marks
    $|V_{\rm eff}|=2J$. Shaded regions mark the spectral gaps that contain
    the two roots, obtained for $N=6765$.}
    \label{fig:2}
\end{figure}

For a fixed $E$, Eq.~\eqref{eq:effectiveAA} is an AA equation with
modulation $V_{\rm eff}(E)$ and eigenvalue $E_{\rm eff}(E)$. For irrational
Diophantine $\beta$ \cite{Jitomirskaya1999}, its
eigenstates are exponentially localized when $|V_{\rm eff}(E)|>2|J|$ and
extended when $|V_{\rm eff}(E)|<2|J|$. The condition
\begin{equation}
|V_{\rm eff}(E)|=2|J|
\label{eq:criterion}
\end{equation}
therefore separates the two kinds of states. Its roots are
\begin{equation}
E_c^{(\pm)}=\omega_Q+\frac{m g_0^2}{\pm2J-V_T},
\label{eq:edges}
\end{equation}
and we refer to them as the mobility edges of the hybrid chain. For a
localized state the inverse localization length is
\begin{equation}
\xi^{-1}(E)=\ln\left|\frac{V_{\rm eff}(E)}{2J}\right|.
\label{eq:xiE}
\end{equation}

The two parts of the QO self-energy play different roles. The uniform
part, $g_0^2/(E-\omega_Q)$ in Eq.~\eqref{eq:eeff}, shifts the energy of a
state but does not enter Eq.~\eqref{eq:criterion}. The modulated part,
$mg_0^2/(E-\omega_Q)$ in Eq.~\eqref{eq:veff}, adds to the TNA associated
modulation and creates the edges. We deliberately choose the subcritical regime $V_T<2|J|$
to isolate the effect of the QOs, since all bulk states
of the bare TNA chain are extended in this regime.
Near the QO resonance, the modulated part of the
self-energy grows without bound and pushes
$|V_{\rm eff}|$ above $2|J|$. This is the Fano mechanism
of the present chain: a narrow resonance induces
localization of the available eigenstates within an
energy window around $\omega_Q$.

Figure~\ref{fig:2} shows $|V_{\rm eff}(E)|/2J$ for $\omega_Q=0$. Far from
the resonance it approaches the subcritical value $V_T/2J$. At
$E=\omega_Q-mg_0^2/V_T$ the resonant term cancels the TNA associated modulation,
and $V_{\rm eff}$ vanishes. Between $E_c^{(-)}$ and $E_c^{(+)}$ it exceeds
one, apart from the pole at $\omega_Q$.

Equation~\eqref{eq:edges} gives the energies at which the character of the
states changes, but it does not guarantee that eigenstates exist there. A
root can lie in a spectral gap, and for $\omega_Q=0$ both roots do (shaded
in Fig.~\ref{fig:2}). Section~\ref{sec:support} explains why this happens
and how $\omega_Q$ can be chosen to place an edge inside the spectrum.
Equation~\eqref{eq:xiE} likewise applies only to eigenstates. 

With loss, the same elimination gives a complex modulation,
\begin{equation}
V_{\rm eff}(\omega)=V_T+\frac{m g_0^2}{\omega-\omega_Q+i\gamma_Q/2},
\label{eq:complexV}
\end{equation}
and a complex energy shift $\Sigma_n(\omega)= g_0^2/(\omega-\omega_Q+i\gamma_Q/2)$. The
duality argument then no longer gives an exact phase boundary. For lossy
chains we therefore compute complex eigenvalues and right eigenvectors
from Eq.~\eqref{eq:fullmatrix}, and use Eq.~\eqref{eq:edges} as the
lossless reference.

\subsection{Localization and radiation diagnostics}
\label{sec:diag}

For a normalized hybrid eigenvector $\nu$, we combine the TNA and QO
amplitudes on each site into the site weight
\begin{equation}
w_n^{(\nu)}=|a_n^{(\nu)}|^2+|d_n^{(\nu)}|^2,
\qquad \sum_n w_n^{(\nu)}=1.
\end{equation}
The inverse participation ratio,
\begin{equation}
\ipr_\nu=\sum_n\left[w_n^{(\nu)}\right]^2,
\end{equation}
is of order $1/N$ for a state spread over the whole chain and of order one
for a state confined to a few sites. The number of occupied sites is
roughly $1/\ipr_\nu$.

To separate localized from extended states, we follow how the weight
moments $I_s=\sum_n w_n^{\,s}$ change with chain length. For large $N$,
\begin{equation}
I_s\propto N^{-(s-1)D_s},
\qquad
\sum_n w_n\ln w_n\simeq-D_1\ln N,
\label{eq:Dq}
\end{equation}
where the second relation is the limit $s\to1$ of the first. We use the
dimensions $D_1$, $D_2$, and $D_3$; the IPR is the moment with $s=2$.
Extended states have all three equal to one, and localized states have all
three equal to zero. Near a mobility edge the states are critical: their
weight is spread unevenly over the chain, and the three dimensions take
different intermediate values.

We fit $\langle\ln I_s\rangle$ against $\ln N$. The average runs over all
modes in an energy window, first at fixed phase $\phi$ and then over eight
equally spaced phases. Open boundaries can trap states at the chain ends,
so we omit modes with more than half of their weight in the first or last
eight sites. This removes only about ten modes per chain.

Localization alone does not tell how plasmonic a state is. A state can be
strongly localized yet almost entirely QO-like, with little weight on the
TNAs. We therefore also record the TNA fraction
\begin{equation}
f_{\tna,\nu}=\sum_n|a_n^{(\nu)}|^2.
\end{equation}
Only the TNA part couples to external light and produces a near
field, so $f_{\mathrm{TNA}}$ sets how strongly a state can be driven,
detected, or used to address an emitter.

To describe emission into a shared radiation channel, we couple every
TNA to it with the same rate $\gamma_1$ and a phase that advances by $q$
from site to site. The collective radiative width of mode $\nu$ is then
\begin{equation}
\Gamma_{\nu}^{\rm rad}=\gamma_1\left|\sum_n e^{-iqn}a_n^{(\nu)}\right|^2.
\label{eq:radwidth}
\end{equation}
For emission at angle $\vartheta$ from the normal to the chain,
$q=k_0 d\sin\vartheta$, where $k_0=\omega/c$ is the free-space wavenumber
and $d$ the spacing. Only the toroid amplitudes enter, since the QO
dipoles are much weaker than the plasmonic ones.
It is large when many TNAs radiate in phase with the channel and small
when their contributions cancel. Collective, superradiant, and subradiant
emission in open arrays is well established in atomic and plasmonic
systems
\cite{Dicke1954,Rotter2009,Celardo2013,Teperik2012,AsenjoGarcia2017,Masson2022,Sonnefraud2010}.

\subsection{Analytical localization--radiation relation}

Consider an exponentially localized TNA envelope centered at $n_0$,
\begin{equation}
u_n=A r^{|n-n_0|},\qquad r=e^{-1/\xi}.
\end{equation}
Normalization gives $A^2=(1-r^2)/(1+r^2)$. The radiation amplitude is a geometric sum,
\begin{equation}
\sum_n e^{-iqn}u_n=A\,\frac{1-r^2}{1-2r\cos q+r^2},
\end{equation}
and Eq.~\eqref{eq:radwidth} then gives
\begin{equation}
\frac{\Gamma_{\rm rad}(q,\xi)}{\gamma_1}=
\frac{(1-r^2)^3}
{(1+r^2)\left(1-2r\cos q+r^2\right)^2}.
\label{eq:gamma_xi}
\end{equation}
For a phase-matched channel $q=0$ and $\xi\gg1$,
\begin{equation}
\Gamma_{\rm rad}\simeq4\gamma_1\xi,
\label{eq:asymptote}
\end{equation}
while a mode spread evenly over the whole chain gives
$\Gamma_{\rm rad}=N\gamma_1$. Localization therefore replaces the size of
the chain by the size of the mode: only the TNAs inside the envelope
radiate together.

Equation~\eqref{eq:gamma_xi} also shows that size alone does not decide
brightness. An extended mode whose phase does not match the channel can be
nearly dark, while a mode on a few TNAs still radiates at a rate of
order $\gamma_1$ in every channel.

The formula assumes two things: the mode lies entirely on the TNAs,
and its amplitudes all have the same sign. A hybrid mode with TNA fraction
$f_{\tna}$ radiates at most $f_{\tna}$ times this value. If the amplitudes
alternate in sign from site to site, the envelope radiates as it would in
the channel $q+\pi$, so a phase-matched channel sees it as nearly dark.

\section{Numerical results}
\label{sec:sec3}
We set $\hbar=1$ and measure all energies in units of $J$. Unless stated
otherwise, we use open boundaries with site indices $n=1,\ldots,N$,
$\beta=(\sqrt5-1)/2$, $V_T=1.15$, $g_0=0.90$, $m=0.85$, $\omega_Q=0$, and
$\phi=0.20$. The onsite frequencies span $2V_T$, and the active branch of
Sec.~\ref{sec:geometry} covers about $0.95$~eV, so $V_T=1.15J$ keeps
every $\omega_n$ inside it for any $\hbar J\lesssim0.4$~eV. Since
$V_T<2J$, the TNAs alone are extended, so any localization in the
hybrid chain must come from the QOs. For these parameters
Eq.~\eqref{eq:edges} gives $E_c^{(-)}=-0.219$ and $E_c^{(+)}=0.810$.
Section~\ref{sec:support} treats a detuned QO.

\subsection{Exact hybrid eigenstates}
\label{sec:edges}

\begin{figure}[h]
    \centering
    \includegraphics[width=\linewidth]{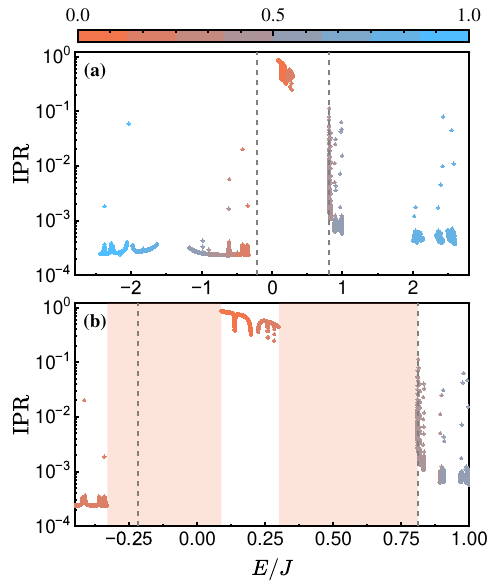}
    \caption{Eigenstates of the lossless TNA--QO Hamiltonian for
    $\omega_Q=0$, $N=6765$, and $\phi=0.20$. (a) Site IPR versus
    eigenenergy. The color scale gives the TNA fraction $f_{\tna}$.
    (b) Enlarged view of $-0.45\le E/J\le1.0$ with the same color scale.
    Dashed lines mark $E_c^{(-)}/J=-0.219$ and $E_c^{(+)}/J=0.810$, and
    shaded regions in (b) mark the spectral gaps that contain them. Modes
    with more than half of their weight in the first or last eight sites
    are not shown.}
    \label{fig:3}
\end{figure}

Figure~\ref{fig:3}(a) shows the site IPR of every eigenstate of the
lossless hybrid matrix for $N=6765$. Most states have a small IPR, of the
order of $1/N$, and are spread over the whole chain. A single group of
states has an IPR close to one. These states lie just above the QO
resonance, between $\omega_Q$ and $E_c^{(+)}$, which is exactly where the
resonant term pushes $|V_{\rm eff}|$ above $2J$. The most strongly localized states carry most of their hybrid weight on
one or two lattice sites, with exponentially decaying tails away from
their localization centers, and a transfer-matrix calculation of the
Lyapunov exponent \cite{Yildiz2026thuemorse} confirms the localization
length of Eq.~\eqref{eq:xiE}.

The window between $E_c^{(-)}$ and $\omega_Q$ also satisfies
$|V_{\rm eff}|>2J$, but it contains no states. This interval lies inside a
spectral gap, so the chain has localized states only on one side of the
resonance.

The color scale shows how plasmonic each state is. The localized states
are mostly QO-like, with a small TNA fraction. The reason is the resonant
denominator $E-\omega_Q$. It makes the modulation strong near the
resonance, which localizes the states, but it also makes the QO amplitude
$d_n=g_na_n/(E-\omega_Q)$ large, which removes weight from the TNAs.
Moving away from $\omega_Q$, the localized states become less confined and
more plasmonic. The extended states far from the resonance are mostly
plasmonic. Strong localization and large plasmonic weight therefore pull
in opposite directions, and the most localized states are not the
brightest plasmonic modes.

Figure~\ref{fig:3}(b) shows the region around the two roots. The IPR
changes by about three orders of magnitude between the localized band and
the extended bands on either side. No states with intermediate IPR lie in
between, because both roots fall inside spectral gaps (shaded). The change
from localized to extended states is therefore abrupt and happens across a
gap, not continuously through a band. Section~\ref{sec:support} shows how
a detuned QO moves the edge into a band.

\subsection{Finite-size scaling}
\label{sec:fss}

A single chain cannot fully separate a localized state from an extended
state whose extent happens to be smaller than $N$. We therefore follow how
the IPR changes with system size. An extended state spreads over the whole
chain, so its IPR falls as $N^{-1}$. A localized state keeps its size, so
its IPR does not depend on $N$. We use chain lengths from $N=233$ to $6765$
along the Fibonacci sequence and eight equally spaced phases
$\phi_k=0.20+2\pi k/8$, and we fit over the four largest sizes.

\begin{figure}[h]
    \centering
    \includegraphics[width=\linewidth]{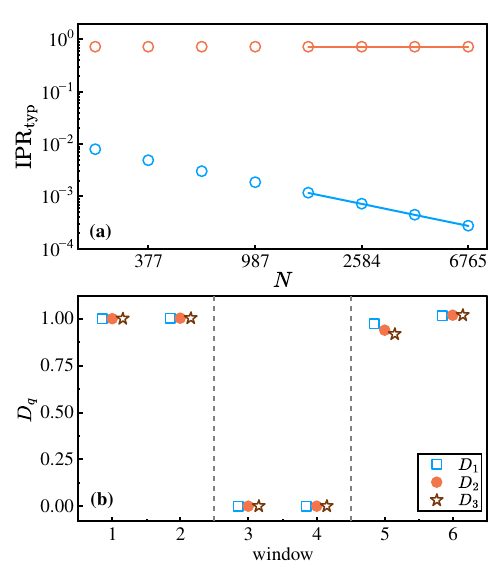}
    \caption{Finite-size scaling for $\omega_Q=0$ with $N=233$--$6765$ and
    eight phases $\phi$. (a) Typical site IPR versus $N$ in $0.08<E/J<0.20$
    (orange) and $-1.8<E/J<-0.7$ (blue). Lines are fits over
    $N=1597$--$6765$. (b) $D_1$, $D_2$, and $D_3$ in six energy windows,
    fitted over $N=1597$--$6765$. The windows are 1: $-1.8<E/J<-0.7$;
    2: $-0.6$ to $-0.33$; 3: $0.08$--$0.20$; 4: $0.22$--$0.30$;
    5: $0.81$--$0.86$; 6: $0.89$--$1.10$. Dashed lines mark
    $E_c^{(-)}$, between windows 2 and 3, and $E_c^{(+)}$, between windows 4
    and 5.}
    \label{fig:4}
\end{figure}

Figure~\ref{fig:4}(a) shows the typical IPR in two energy windows. In the
localized band the IPR stays constant as the chain grows by a factor of
almost thirty. In a window far from the resonance it falls exactly as
$N^{-1}$. The fitted correlation dimension $D_2$ is zero in the first case
and one in the second, both to within $10^{-3}$.

Figure~\ref{fig:4}(b) extends this test to six windows on both sides of
the two gaps and adds $D_1$ and $D_3$. For a localized or an extended
state the three dimensions are equal, with values zero and one. They
differ only when the weight of a state is distributed unevenly over many
scales, as for critical states. In both windows of the localized band, all
three dimensions are zero. These states are confined to one or two
TNAs, far smaller than any chain we use. In the windows below the lower
gap and far above the upper gap, all three dimensions are close to one.
The small excess above one in window 6 comes from residual weight near the
chain ends.

Window 5, just above the upper gap, behaves differently. Here the three
dimensions separate slightly, with $D_1>D_2>D_3$, and all of them lie a
little below one. These states sit at the bottom of an extended band,
where the weight is still uneven on the scale of the chain. When the
smallest sizes are removed from the fit, the values move toward one. The
spread is therefore a finite-size effect at the band edge and not a
separate phase. No window shows the intermediate values expected at a
mobility edge inside a band, because both roots lie in gaps.

\begin{figure}[h]
\includegraphics[width=\linewidth]{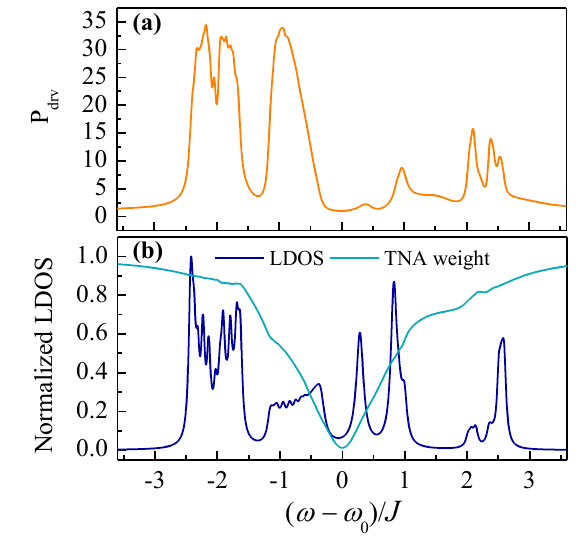}
\caption{Driven response of the dissipative TNA--QO chain for
$\omega_Q=0$, $N=55$, $\phi=0.20$, $\kappa/J=0.06$, and
$\gamma_Q/J=0.15$, with the source on TNA 28. (a) Driven TNA
participation number. (b) Normalized LDOS at the source
and total TNA weight.}
\label{fig:5}
\end{figure}

\subsection{Driven Fano response}
\label{sec:driven}

The eigenstates describe the lossless chain. An experiment instead drives
a lossy chain at a chosen frequency and measures the response. We
therefore add a TNA linewidth $\kappa/J=0.06$ and a QO linewidth
$\gamma_Q/J=0.15$, excite only the central TNA, and solve
\begin{equation}
\bm\Psi(\omega)=\left(\omega I-\mathcal H\right)^{-1}\bm F,
\end{equation}
where $\mathbf F$ is nonzero only on that TNA and
$G(\omega)=(\omega I-\mathcal H)^{-1}$ is the Green's function of the
lossy chain. We characterize the response at the source by the local
density of states (LDOS) on the driven TNA, which is proportional to
$-\mathrm{Im}\,G_{nn}(\omega)$. Eliminating the QOs at the drive frequency gives the same TNA
response from an AA chain with the complex modulation of Eq.~(\ref{eq:complexV}); we
solve the full matrix, which also gives the QO amplitudes. To measure how many TNAs
share the driven intensity, we use the participation number
\begin{equation}
P_{\rm drv}(\omega)=\frac{\left(\sum_n|a_n|^2\right)^2}{\sum_n|a_n|^4}.
\end{equation}
It equals one when all the intensity sits on a single TNA and grows
with the number of excited TNAs.

Figure~\ref{fig:5}(a) shows how many TNAs share the driven intensity.
Away from the resonance the response spreads over many TNAs, and
$P_{\rm drv}$ is large. Across the localized window, from the resonance up
to the upper gap, it stays close to one or two: the field remains on the
excited TNA and its nearest neighbors. The other peaks and dips come
from the discrete spectrum of the finite chain.

Figure~\ref{fig:5}(b) shows where the energy goes. Exactly at the QO resonance the self-energy on the excited TNA
becomes large, of order $g_n^2/\gamma_Q$, which pushes this TNA far
out of tune. Its LDOS therefore has a Fano dip, and the total TNA weight falls almost to zero because the energy
is taken up by the QOs. Slightly above the resonance the LDOS peaks inside the localized band, where the source couples to the
localized hybrid states. These states are mostly QO-like, as
Fig.~\ref{fig:3} showed, so the TNA weight there stays low. A strong local
response therefore does not mean a large plasmonic population or strong
radiation, which is why we evaluate the TNA fraction and the radiative
linewidth separately.

An absorbing resonance can concentrate a driven field even without
localized eigenstates, so the contraction alone does not prove
localization. That proof comes from the lossless eigenstates and the
finite-size scaling of Secs.~\ref{sec:edges} and \ref{sec:fss}. The driven
calculation answers a practical question: whether local illumination or a
nearby emitter can reach the localized states through a frequency scan.

\subsection{Loss, dephasing, and observability}
\label{sec:loss}

Previous section examined the response to a local drive at fixed linewidths. We now vary the TNA and QO linewidths, \(\kappa\) and \(\gamma_Q\), independently up to \(0.6J\) and compute the complex eigenvalues and right eigenvectors of Eq. \eqref{eq:fullmatrix}. The eigenvectors allow us to assess whether the spatial confinement of the localized modes persists, while the complex eigenvalues determine whether neighboring modes can be resolved in frequency.

Localization survives loss. Over the whole range, the ratio of the mean
IPR in the localized and extended windows changes by less than $0.2\%$.
The reason is simple. A common linewidth on both sublattices,
$\kappa=\gamma_Q$, only shifts every eigenvalue by the same imaginary amount
and leaves the eigenvectors exactly unchanged. Only the difference
$\kappa-\gamma_Q$ matters, and it acts like a small imaginary detuning of
the QOs. This changes how strongly the TNA and QO amplitudes mix, but not
the spatial confinement, which is set by the quasiperiodic modulation.

\begin{figure}[h]
    \centering
    \includegraphics[width=\linewidth]{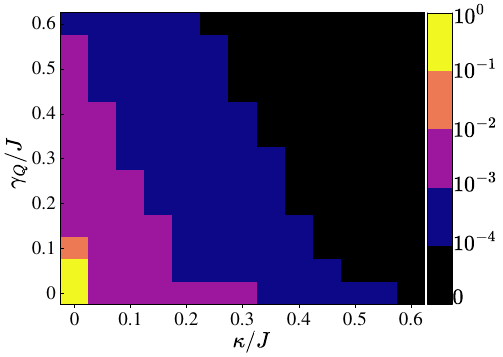}
    \caption{Fraction of complex poles whose linewidth $-2\,{\rm Im}\,E_\nu$
    is smaller than the local level spacing, as a function of the TNA
    linewidth $\kappa$ and the QO linewidth $\gamma_Q$, for $\omega_Q=0$,
    $N=233$, and eight phases. The color scale is logarithmic, with one color
    per decade.}
    \label{fig:6}
\end{figure}

Resolving individual modes is much harder. We order the complex poles by
their real parts, take the local level spacing $\delta_\nu$ from the
neighboring poles, and call a mode resolved when its linewidth is smaller
than this spacing,
\begin{equation}
-2\,\mathrm{Im}\,E_\nu<\delta_\nu.
\end{equation}
Figure~\ref{fig:6} shows that almost no modes pass this test once either
linewidth is a few percent of $J$. Two effects work together. First, the
levels are dense. Localized states on distant TNAs do not repel each
other, so many of them crowd into a narrow band, and the spacing shrinks
further as the chain grows. Second, the linewidth of a hybrid mode is a
weighted mix of $\kappa$ and $\gamma_Q$, set by its TNA fraction. The
localized states are mostly QO-like, so their linewidth follows $\gamma_Q$
and easily exceeds the spacing. Only when one linewidth is close to zero
can the modes dominated by the other sublattice stay sharp, which is why
the resolved fraction rises only along the two axes of Fig.~\ref{fig:6}.

Loss therefore blurs the spectrum but not the spatial pattern. A
mode-by-mode spectral assignment would require lower damping, a larger
coupling $J$, or a shorter chain, where the level spacing is larger.
Near-field or time-resolved measurements, which probe where the energy
sits rather than which peak it belongs to, are better suited to observing
the localized states. Similar masking of localized eigenvectors by damping
has been reported in plasmonic chains \cite{Hu2024,Hu2026}.

\subsection{Long-range hopping and mechanism controls}
\label{sec:controls}

Plasmonic coupling is not limited to nearest neighbors. The near field of
a TNA also reaches the second and third neighbors. We therefore replace
$J$ by a dipolar law $J_r=Jr^{-3}$ or by exponential hopping
$J_r=Je^{-p(r-1)}$, keeping the nearest-neighbor value at $J$. Long-range
hopping breaks the self-duality behind Eq.~\eqref{eq:edges}, so the roots
become only approximate boundaries.

\begin{figure}[h]
    \centering
    \includegraphics[width=\linewidth]{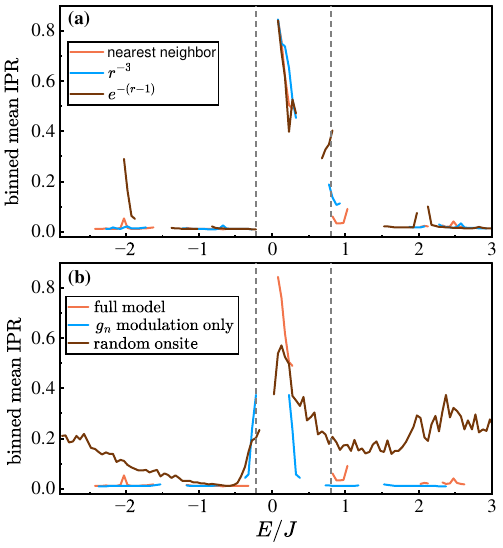}
    \caption{Energy-binned site IPR for $\omega_Q=0$, $N=144$, and eight
    phases, in bins of width $0.05J$. (a) Nearest-neighbor, $r^{-3}$, and
    exponential ($p=1$) hopping. (b) Full model, QO-coupling modulation
    only ($V_T=0$), and random onsite values. Dashed lines mark
    $E_c^{(-)}/J=-0.219$ and $E_c^{(+)}/J=0.810$. Modes with more than
    half of their weight in the first or last eight sites are omitted.}
    \label{fig:7}
\end{figure}

Figure~\ref{fig:7}(a) shows that the localized band survives for every
hopping law. Its states keep nearly the same IPR. This is expected: the
localization comes from the resonant self-energy on each site, which does
not depend on how far the hopping reaches. Longer-range hopping mainly
adds new localized states near $E_c^{(+)}$, and the slowest decay also
localizes a group near the bottom of the spectrum. Such extra structure is
typical of long-range quasiperiodic chains
\cite{Biddle2010,Hu2024,Yildiz2026helical}. The dashed lines should therefore be read as
the nearest-neighbor reference.

Figure~\ref{fig:7}(b) separates the ingredients of the effect. With
identical TNAs ($V_T=0$), modulating the QO coupling alone already
produces localized states. Equation~\eqref{eq:edges} then gives symmetric
edges at $\pm m g_0^2/2J$, and the localized states lie on both sides of the resonance, between
these edges and the spectral gap that surrounds $\omega_Q$. Adding the
TNA modulation gives the full model. It shifts the edges to the
asymmetric values of Eq.~\eqref{eq:edges}, places the lower side inside a
gap, and strengthens the localization. The TNA aspect ratio therefore
acts as a tuning knob for a window that the QOs create. Random values,
obtained by replacing $\cos\theta_n$ with $\cos2\pi u_n$ for random $u_n$,
raise the IPR at the band edges and near the resonance, where the QOs
amplify the disorder, but there is no sharp window and no predictable
edge. Together with Sec.~\ref{sec:elimination}, where the uniform part of the
self-energy only shifts the energies, this shows that the narrow,
predictable window is a property of the quasiperiodic part of the
resonant self-energy.

The TNA geometry that sets the onsite resonance can also change the
coupling between neighbors. We test this with a bond amplitude that
follows the same quasiperiodic phase,
\begin{equation}
J_n=J\left[1+\lambda_J\cos\!\left(2\pi\beta\left(n+\tfrac12\right)+\phi\right)\right],
\label{eq:bond}
\end{equation}
where $J_n$ couples sites $n$ and $n+1$, and $\lambda_J$ goes up to $0.30$,
so the bonds vary by up to $30\%$. The localized band survives. With
$N=233$--$6765$ and eight phases, $D_2$ stays at zero in the localized band
and at one in an extended window for every $\lambda_J$. The IPR contrast
between the two windows decreases somewhat as $\lambda_J$ grows. This
comes from the extended states, which pick up extra spatial structure from
the modulated bonds, while the localized states keep almost the same IPR.
The bond modulation therefore makes the extended states less uniform but
does not delocalize the Fano band.

\subsection{Localization and collective radiative linewidth}
\label{sec:radiation}

A shared radiation channel couples to the sum of all TNA amplitudes,
weighted by the channel phase $e^{-iqn}$. The collective linewidth
therefore depends on two things: how many TNAs a mode occupies, and
whether their amplitudes add in phase. Equation~\eqref{eq:gamma_xi}
separates these two ingredients for an exponential envelope.

\begin{figure}[h]
    \centering
    \includegraphics[width=\linewidth]{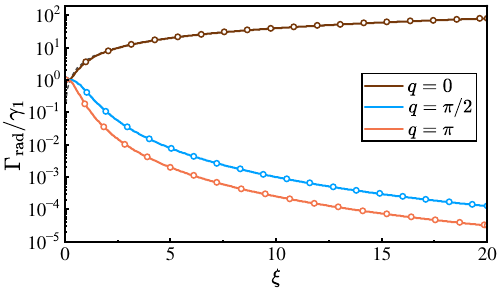}
    \caption{Collective radiative linewidth of an exponentially localized
    TNA mode versus localization length $\xi$, for three radiation-channel
    phases $q$. Lines show Eq.~\eqref{eq:gamma_xi}, and circles show the
    direct sum over a 401-site chain. The dashed line is the $q=0$
    asymptote $\Gamma_{\rm rad}=4\gamma_1\xi$. The shaded band marks the
    localization lengths of the localized hybrid states in
    Fig.~\ref{fig:3}.}
    \label{fig:8}
\end{figure}

Figure~\ref{fig:8} shows this result. A mode confined to one site has a
linewidth close to $\gamma_1$ in every channel, because there is no phase
to accumulate across it. As $\xi$ grows, the behavior depends on the
channel. For $q=0$ the amplitudes add in phase, and the linewidth grows as
$4\gamma_1\xi$, the number of TNAs that radiate together. For
$q=\pi/2$ and $q=\pi$ neighboring amplitudes partly cancel, and the
linewidth falls as the mode spreads. A wider mode is therefore brighter in
one channel and darker in another. Localization length alone does not
decide whether a mode is bright or dark. The direct sum over a 401-site
chain agrees with Eq.~\eqref{eq:gamma_xi} at every $\xi$.

\begin{figure}[h]
    \centering
    \includegraphics[width=\linewidth]{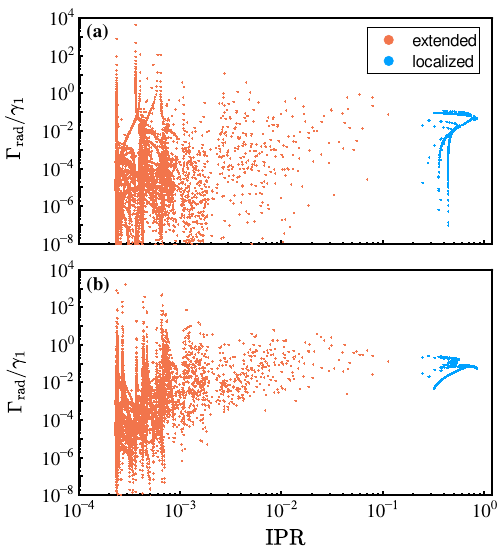}
    \caption{Collective radiative linewidth of the exact lossless
    eigenmodes for $\omega_Q=0$, $N=6765$, and $\phi=0.20$, versus site IPR,
    for radiation-channel phases (a) $q=0$ and (b) $q=\pi/2$. Blue and
    orange points are states with $|V_{\rm eff}(E)|>2J$ and
    $|V_{\rm eff}(E)|<2J$. Modes with more than half of their weight in the
    first or last eight sites are not shown.}
    \label{fig:9}
\end{figure}

Equation~\eqref{eq:gamma_xi} assumes a purely plasmonic mode with a smooth
envelope. It is therefore an upper bound for the hybrid modes. We next
evaluate Eq.~\eqref{eq:radwidth} with the exact eigenvectors of
Fig.~\ref{fig:3}. Figure~\ref{fig:9} plots the linewidth against the site
IPR for $q=0$ and $q=\pi/2$.

The extended modes span more than ten orders of magnitude. A few of them
are strongly superradiant: they cover the whole chain with a phase pattern
that matches the channel, and their linewidth grows with $N$, reaching
thousands of $\gamma_1$ for $N=6765$. Most extended modes are nearly dark,
because their phases cancel. Spreading over many sites thus makes a mode
either very bright or very dark, depending on its phase pattern.

\begin{figure}[h]
    \includegraphics[width=\linewidth]{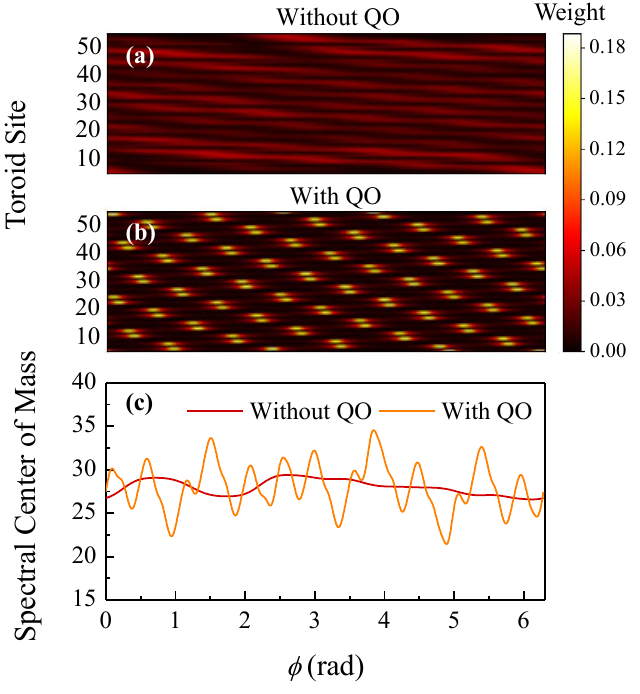}
    \caption{Phase-resolved local TNA spectral weight for $N=55$, probe
    frequency $\omega/J=0.20$, and $\kappa/J=\gamma_Q/J=0.06$. (a) Weight on
    each site versus $\phi$ for the TNA chain without QOs, $V_T/J=1.15$, and (b) with QOs, $g_0/J=0.90$, $m=0.85$, and $\omega_Q=0$.
    The weight is normalized at each phase, and both maps share one color
    scale. (c) Spectral center of mass $\sum_n n\tilde{\mathcal L}_n$
    versus $\phi$ without and with QOs.}
    \label{fig:phason}
\end{figure}

The localized modes behave differently. They occupy a narrow range of
linewidths, of order one tenth of $\gamma_1$, and this range hardly
changes between $q=0$ and $q=\pi/2$. This is the small-$\xi$ behavior of
Fig.~\ref{fig:8}: a mode spread over one or two TNAs accumulates little
phase, so the channel phase matters little. The linewidths are well below
the curve of Eq.~\eqref{eq:gamma_xi} for the same $\xi$, for two reasons.
These states are mostly QO-like, so only a small fraction of their weight
sits on the TNAs and radiates. Their TNA amplitudes also change sign
between neighboring sites, which cancels part of the remaining sum.
Even after dividing by the TNA fraction, the linewidths stay below the
exponential-envelope value.

The two classes of states therefore play different roles. Extended modes
provide collective channels that can be strongly superradiant or
subradiant. Localized modes keep a finite, nearly channel-independent
linewidth on one or two TNAs, so they radiate in a site-selective way
without becoming dark.

\subsection{Phase-controlled local spectral weight}
\label{sec:phase}

The phase $\phi$ slides the quasiperiodic pattern along the chain. It
therefore changes which TNAs carry the strongest local response at a
given frequency. We now ask whether the QOs make this response
controllable, by comparing a chain with and without them. We use the lossy driven chain of Sec.~\ref{sec:driven}, now with the
source placed on each TNA in turn, for $N=55$, a probe frequency
$\omega/J=0.20$ inside the localized band of Fig.~\ref{fig:3}, and equal
linewidths $\kappa/J=\gamma_Q/J=0.06$. Equal linewidths leave the
eigenvectors unchanged (Sec.~\ref{sec:loss}), so the spatial pattern
comes from the same states as in the lossless chain. The LDOS on TNA $n$ is
\begin{equation}
\mathcal L_n(\omega,\phi)=-2\,\mathrm{Im}\,G_{nn}(\omega,\phi),
\label{eq:Ln}
\end{equation}
the response of TNA $n$ to a drive on the same TNA. Each mode
contributes a Lorentzian of width $\Gamma_\nu$ centred at
$\varepsilon_\nu$, weighted by its amplitude on that TNA, so
$\mathcal L_n$ is the local spectral weight seen by a source, or an
emitter, placed there. We normalize it at each phase,
$\tilde{\mathcal L}_n=\mathcal L_n/\sum_j\mathcal L_j$, so that the
weights sum to one. The number of TNAs that share the response is
measured by the participation number
\begin{equation}
P_{\mathcal L}(\omega,\phi)=\Big[\sum_n\tilde{\mathcal L}_n^2\Big]^{-1},
\label{eq:PL}
\end{equation}
which equals one when the weight sits on a single TNA and $N$ when it
is spread evenly. The spectral center of mass,
$\bar n(\phi)=\sum_n n\,\tilde{\mathcal L}_n$, shows where the response
sits along the chain.

Without QOs, the TNA modulation alone is below the AA threshold, and
every state is extended. Fig.~\ref{fig:phason}(a) shows the
result. The weight is spread over most of the chain, and changing $\phi$
only slides a set of broad, weak stripes along it. On average about 40
TNAs share the response, and the center of mass in
Fig.~\ref{fig:phason}(c) moves by fewer than three sites over a full
period of $\phi$.

With QOs, the picture changes completely. At this probe frequency the
resonant self-energy of Eq.~\eqref{eq:veff} pushes the effective modulation
above the AA threshold, so the response comes from localized hybrid
states. Fig.~\ref{fig:phason}(b) shows sharp, bright hotspots on one or two TNAs.
The participation number drops to about 13, and the peak weight on a
single TNA rises by a factor of three. As $\phi$ changes, a hotspot
fades on one TNA and a new one appears elsewhere, and the center of
mass jumps across about 13 sites.

The phase dependence itself is not new: any quasiperiodic chain responds
to $\phi$, and a strongly localized AA chain also has phase-dependent
localized states. What the QOs add is localization in a chain that would
otherwise be extended. The TNAs stay below the AA threshold, and the
QOs create localized states only near their resonance. The phase then
chooses which TNA hosts the hotspot. This gives two independent
controls: the frequency selects the localized window, and the phase
selects the site.

The motion of the center of mass in Fig.~\ref{fig:phason}(c) is not the
transport of a single state, and it is not topological pumping. At a fixed
probe frequency several localized hybrid states contribute, each on a
different TNA. Changing $\phi$ shifts their energies, and the dominant
weight switches from one state to another. The jumps in the center of mass
are these switches between localization centers.

These maps translate directly into emitter observables. A narrow quantum
emitter coupled with strength $g_e$ to TNA $m$ acquires the self-energy
$g_e^2G_{mm}(\omega)$, so its Purcell decay rate is proportional to the
local spectral weight $\mathcal L_m$
\cite{Purcell1946,Chance1978,Sauvan2013,Lalanne2018,Kristensen2020}.
Figure~\ref{fig:phason} shows the relative strength of this contribution across sites at each modulation phase. In the presence of the QOs, the strongest coupling is concentrated near the hotspots, whose positions shift with the modulation phase.

\section{Placing the mobility edge inside the spectrum}
\label{sec:support}

The analytical localization thresholds $E_c^{(\pm)}$
need not belong to the hybrid spectrum. As established
in generalized quasiperiodic models~\cite{wang2023engineering},
an analytical mobility-edge condition represents a
genuine mobility edge only when it intersects
the energy spectrum. At a root, Eq.~\eqref{eq:effectiveAA} is the
critical AA equation, so an eigenstate at $E_c$ requires
\begin{equation}
E_{\rm eff}(E_c)\in\sigma_{\rm AA}[J,2J],
\label{eq:support}
\end{equation}
where $\sigma_{\rm AA}[J,V]$ is the spectrum of the AA operator with
modulation $V$. At $V=2J$ this spectrum is a Cantor set of zero measure
\cite{Last1994,Bellissard1982,AvilaJitomirskaya2009}. A root chosen
without regard to Eq.~\eqref{eq:support} therefore falls in a gap. This
holds for any mobility edge obtained from an energy-dependent
self-duality condition, not only for our parameters.

\begin{figure}[h]
\includegraphics[width=\columnwidth]{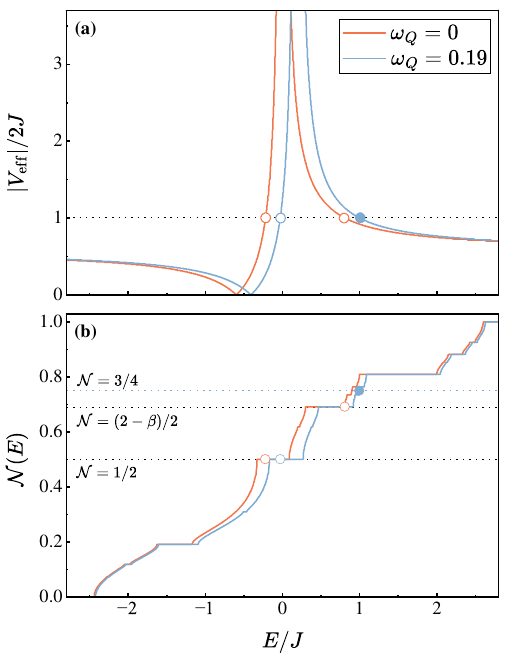}
\caption{(a) $|V_{\rm eff}(E)|/2J$ for $\omega_Q=0$ and $\omega_Q/J=0.19$.
Circles mark the roots of $|V_{\rm eff}|=2J$; the filled circle is
$E_c/J=1$ for $\omega_Q/J=0.19$. (b) Integrated density of states
$\mathcal N(E)$ for the same detunings, from $L=1.35\times10^6$ and eight
phases, with circles at the same roots. Dotted lines mark
$\mathcal N=1/2$, $(2-\beta)/2$, and $3/4$.}
\label{fig:sec5spec}
\end{figure}

For $\omega_Q=0$ both roots lie in gaps. The integrated density of states
in Fig.~\ref{fig:sec5spec}(b) is flat at both roots, with values $1/2$ and
$(2-\beta)/2$. These are allowed gap labels $(p+q\beta)/2$ with integer
$p$ and $q$ \cite{Bellissard1982,JohnsonMoser1982}, so the gaps do not
close as $N$ grows.

The QO detuning can move an edge into the spectrum. Equation~\eqref{eq:support}
requires $E_{\rm eff}(E_c)$ to lie in the critical AA spectrum, so we
look for a point that is guaranteed to belong to it. The AA spectrum is
symmetric about zero: the transformation $a_n\to(-1)^n a_n$ together with
$\phi\to\phi+\pi$ maps $E$ to $-E$, and for irrational $\beta$ the
spectrum does not depend on $\phi$. The AA integrated density of states
at zero is therefore $\mathcal N_{\rm AA}(0)=1/2$. Inside a gap of the AA
spectrum the integrated density of states can only take the values
$\{q\beta\}$ with integer $q$, and $\{q\beta\}=1/2$ would
make $\beta$ rational. The energy $E=0$ thus cannot lie in a gap, and it
belongs to $\sigma_{\rm AA}[J,2J]$ even though this set has zero measure.
We therefore require $E_{\rm eff}(E_c)=0$. Writing
$d_s=mg_0^2/(2sJ-V_T)$ with $s=\pm1$, the two conditions
$V_{\rm eff}(E_c)=2sJ$ and $E_{\rm eff}(E_c)=0$ give
\begin{equation}
\omega_Q=-d_s+\frac{g_0^2}{d_s},
\label{eq:wqrule}
\end{equation}
and the edge then lies at $E_c^{(s)}=(2sJ-V_T)/m$, independent of $g_0$.
For our parameters and $s=+1$, $\omega_Q/J=0.19$ and $E_c/J=1$
[Fig.~\ref{fig:sec5spec}(a)]. Only the QO frequency changes; the TNA
modulation and the coupling are the same as before.

The integrated density of states of the full chain confirms that this
edge lies in the spectrum. The number of eigenvalues of the lossless
$\mathcal H$ below $E$ equals the number of negative eigenvalues of
$\mathcal H-E$. For $E\neq\omega_Q$ the QO block $(\omega_Q-E)I$ of
$\mathcal H-E$ is invertible, and the Schur complement of this block is
\begin{equation}
\hat{H}_{\rm TNA}-E-\frac{G^2}{\omega_Q-E}
=\hat{H}_{\rm AA}\big[V_{\rm eff}(E)\big]-E_{\rm eff}(E),
\end{equation}
the reduced AA operator of Eq.~\eqref{eq:effectiveAA}. Haynsworth's inertia
additivity~\cite{Haynsworth1968} states that the number of negative
eigenvalues of a Hermitian block matrix is the sum of those of the
invertible block and of its Schur complement. The QO block contributes
$N$ negative eigenvalues for $E>\omega_Q$ and none for $E<\omega_Q$, so
\begin{equation}
\mathcal N(E)=\tfrac12\Big[\Theta(E-\omega_Q)
+\mathcal N_{\rm AA}\big(E_{\rm eff}(E)\big)\Big],
\label{eq:haynsworth}
\end{equation}
with $\Theta$ the Heaviside step function. At $E_c$ the AA operator is
critical and $E_{\rm eff}=0$, so $\mathcal N_{\rm AA}=1/2$ as shown above,
and $\mathcal N(E_c)=3/4$. This is not a gap label of the full chain,
since $(p+q\beta)/2=3/4$ would require $p+q\beta=3/2$, which is
impossible for irrational $\beta$. Hence $E_c$ cannot lie in a gap.
Numerically, $\mathcal N$ passes through $3/4$ without a plateau, the
Lyapunov exponent at $E_c$ falls toward zero as the transfer length
grows, and the levels closest to $E_c$ approach it as $N$ increases. The
lower root stays in a gap, because its effective energy lies outside the
critical AA spectrum.

\begin{figure}[t]
\includegraphics[width=\columnwidth]{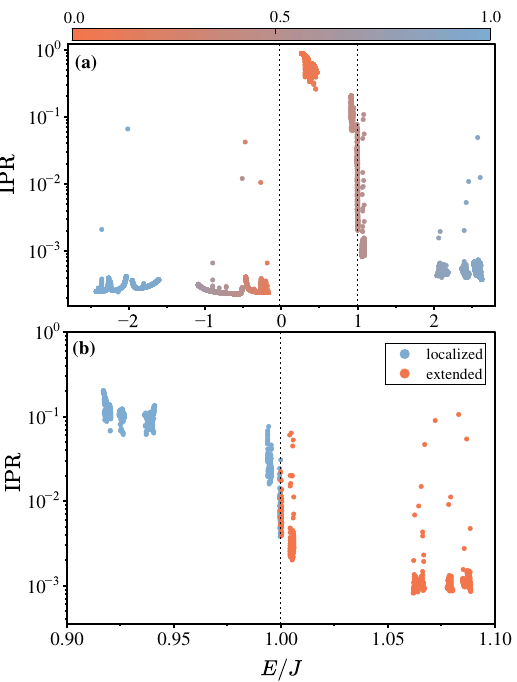}
\caption{Eigenstates for $\omega_Q/J=0.19$, $N=6765$, and $\phi=0.20$.
(a) Site IPR versus eigenenergy. The color scale gives the TNA fraction
$f_{\tna}$. Dotted lines mark $E_c^{(-)}/J=-0.029$ and $E_c/J=1$.
(b) Enlarged view of $0.90\le E/J\le1.10$, with states classified by
$|V_{\rm eff}(E)|>2J$ (localized) and $|V_{\rm eff}(E)|<2J$ (extended).
Modes with more than half of their weight in the first or last eight sites
are not shown.}
\label{fig:sec5eig}
\end{figure}

The eigenstates confirm the edge (Fig.~\ref{fig:sec5eig}). The localized
states now extend up to $E_c$, and the change to extended states happens
inside one band rather than across a gap. The two states closest to $E_c$
spread over the whole chain with strongly fluctuating weights and have an
IPR between the localized and extended values, as expected for critical
states. The localized states near the edge carry a much larger TNA
fraction than at $\omega_Q=0$, so moving the edge also makes them more
plasmonic.

\begin{figure}[t]
\includegraphics[width=\columnwidth]{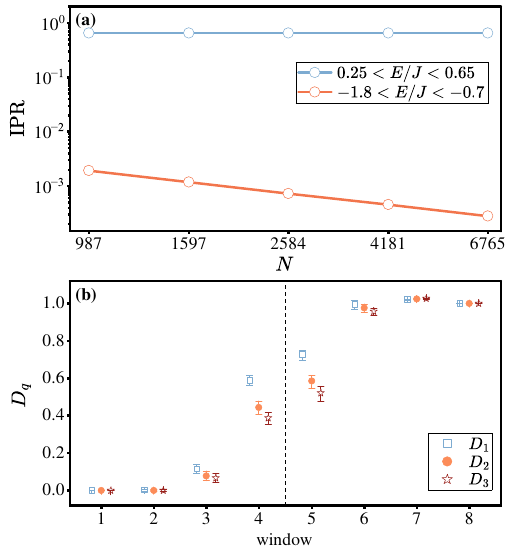}
\caption{Finite-size scaling for $\omega_Q/J=0.19$ with eight phases.
(a) Typical site IPR versus $N$ in two energy windows, fitted over
$N=987$--$6765$. (b) $D_1$, $D_2$, and $D_3$ in eight energy windows,
fitted over $N=1597$--$6765$. The windows are 1: $0.25<E/J<0.65$;
2: $0.90$--$0.97$; 3: $0.990$--$0.997$; 4: $0.997$--$1.000$;
5: $1.000$--$1.003$; 6: $1.003$--$1.010$; 7: $1.03$--$1.10$;
8: $-1.8<E/J<-0.7$. Error bars are $95\%$ bootstrap intervals. The dashed
line marks $E_c/J=1$.}
\label{fig:sec5fss}
\end{figure}

Finite-size scaling (Fig.~\ref{fig:sec5fss}) shows the same crossover.
Far from $E_c$, $D_2$ is zero in the localized band and one in the
extended band. In windows that approach $E_c$ from either side, $D_2$
takes intermediate values that rise steadily through the edge. In the two
windows next to $E_c$, $D_1$ lies above $D_2$ and $D_3$, a signature of
critical states. These are effective exponents for the sizes used,
because the localization length there is comparable to $N$. These results demonstrate that the resonant self-energy provides a means of tuning a mobility edge into the hybrid spectrum, enabling access to critical localization behavior through QO detuning while preserving the underlying lattice geometry.

\section{Discussion}
\label{sec:sec5}
\subsection{Localization from a narrow resonance}

In spacing-modulated plasmonic chains, localization, mobility edges, and
topological states come from modulating the coupling between particles
\cite{Hu2024,Yan2025,Hu2026}. In the TNA chain the aspect ratio
instead sets the onsite frequency at fixed spacing, so the onsite
modulation and the hopping can be designed separately.

The localization mechanism is also different. The TNAs alone are below
the AA threshold, and every state of the bare chain is extended. The QOs
add a resonant, quasiperiodic self-energy that pushes the effective
modulation above the threshold only near their frequency. The chain
therefore localizes in a window whose position follows in closed form from
$\omega_Q$, $g_0$, $m$, and $V_T$. The controls in Fig.~\ref{fig:7} show
that the quasiperiodic part of the self-energy is what creates this
window.

The closed-form edges come with a general caveat. At a root the reduced
chain is exactly critical, its spectrum has zero measure, and the root
generally falls in a gap. This applies to any mobility edge obtained from
an energy-dependent self-duality condition. Detuning the QOs according to
Eq.~\eqref{eq:wqrule} moves the edge into the spectrum, and the integrated
density of states confirms that it is then an eigenenergy.

The localized states are mostly QO-like, so strong localization and large
plasmonic weight pull in opposite directions; moving the edge into the
spectrum raises the plasmonic weight near it. These states keep a small,
nearly channel-independent radiative width, while the extended states
range from superradiant to nearly dark. The phase of the modulation
selects which TNA hosts a localized hotspot, and the frequency selects
the window.

\subsection{Possible applications}

The main use of the localized window is spatial selectivity. The local
spectral weight in Fig.~\ref{fig:phason} is also the Purcell factor of a
narrow emitter placed on each TNA
\cite{Purcell1946,Chance1978,Sauvan2013,Lalanne2018,Kristensen2020}. In
the localized window only an emitter on or next to a hotspot couples
strongly, so neighboring emitters interact weakly. The phase and the
frequency choose which emitter is addressed. This may be relevant to
molecules, quantum dots, color centers, and excitons.

The same window can act as a spectral filter or switch. A broad plasmonic
response then contains a narrow band of localized states, and several QOs
with different detunings could open several windows, extending Fano and
plasmon-induced-transparency concepts
\cite{Fano1961,Miroshnichenko2010,Luk2010,Zhang2008}. Because the window
moves with $\omega_Q$ and the coupling, a change in the QO environment
would also shift where the energy localizes, which offers a spatial
sensing signal in addition to a spectral shift.

These uses require that the localized energy is radiated rather than
dissipated in the metal \cite{Anger2006,Kinkhabwala2009,Koenderink2010}.
Full-wave calculations show that selected TNA aspect ratios and
toroidal dimer modes keep a high radiative efficiency in the visible and
near infrared \cite{Gulucu2025,Gulucu2026}. Our model predicts how the
modes are organized in space and how they share radiation.

\section{Conclusion}
\label{sec:sec6}
We studied a quasiperiodic chain of TNAs in which the
aspect ratio sets the onsite frequency and each TNA couples to a narrow
quantum object with the same quasiperiodic phase. Eliminating the quantum
objects exactly maps the lossless chain onto an Aubry--Andr\'e equation
whose modulation depends on energy. Although the TNAs alone are below
the localization threshold, the resonant self-energy localizes the states
in a window near the quantum-object frequency, and the edges of this
window follow in closed form. Exact diagonalization and finite-size
scaling up to $6765$ sites confirm a sharp separation between localized
and extended states.

These closed-form edges generally lie in spectral gaps because the reduced chain is critical exactly at the edge. The resonant self-energy approach enables a mobility edge to be tuned into the hybrid spectrum through QO detuning, providing access to critical localization behavior without modifying the underlying lattice geometry. The states near the resulting mobility edge also exhibit increased plasmonic weight. The localized states are mostly QO-like and keep a small but finite radiative width, while the extended
states range from superradiant to nearly dark. The localized band
survives loss, long-range hopping, and modulated hopping, although loss
makes individual modes hard to resolve spectrally. The phase of the
modulation selects which TNA hosts a localized hotspot, and the
frequency selects the window. Together these results turn a weakly
modulated plasmonic chain into a frequency- and site-selective platform
for light--matter interaction.

\begin{acknowledgments}
A.G. and T.Y. thank S{\"u}leyman K{\"u}{\c{c}}{\"u}k and
\.{I}rem Temel for fruitful discussions.
E.O.P. acknowledges financial support from Scientific and
Technological Research Council of T{\"u}rkiye (TÜBİTAK) through the CHIST-ERA programme (Grant No. 222N308) and from the Turkish Academy of Sciences (TÜBA) through its Outstanding Young Scientists Award Programme (TÜBA-GEBİP 2025). 
B.T. acknowledges support from TÜBİTAK under
Grant No. 125F435 and TÜBA under Grant No. AD-2026. E.O.P and B.T. also acknowledges support from Bilkent University towards the open access publication costs.  The numerical calculations reported in this paper were performed
at TÜBİTAK ULAKBIM, High Performance and Grid
Computing Center (TRUBA resources).
\end{acknowledgments}

\bibliographystyle{apsrev4-2}
\bibliography{references}

\end{document}